\documentclass[lettersize,journal]{IEEEtran}

\usepackage{cite}
\usepackage{amsmath,amsfonts,amssymb}
\usepackage{algorithmic}
\usepackage{array}
\usepackage[caption=false,font=normalsize,labelfont=sf,textfont=sf]{subfig}
\usepackage{textcomp}
\usepackage{stfloats}
\usepackage{url}
\usepackage{verbatim}
\usepackage{graphicx}
\usepackage{xcolor}
\usepackage{booktabs}
\usepackage{multirow}
\usepackage{balance}
\usepackage[hidelinks]{hyperref}

\hypersetup{
  pdftitle={Anatomical--Functional Perforator Correspondence Measurement by Multimodal DIRT--CTA Fusion in DIEP Flap Planning},
  pdfauthor={Warre Clarys, Jeroen Elegeert, Roanne Van Steen, Simon Verspeek, Filip Thiessen, and Gunther Steenackers},
  pdfkeywords={Dynamic infrared thermography, computed tomography angiography, multimodal measurement, image fusion, perforator mapping, DIEP flap planning},
  bookmarksnumbered=true
}

\def\BibTeX{{\rm B\kern-.05em{\sc i\kern-.025em b}\kern-.08em
T\kern-.1667em\lower.7ex\hbox{E}\kern-.125emX}}

\begin{document}

\bstctlcite{BSTcontrol}

\title{Anatomical--Functional Perforator Correspondence Measurement by Multimodal DIRT--CTA Fusion in DIEP Flap Planning}

\author{Warre~Clarys,
Jeroen Elegeert,
Roanne~Van~Steen,
Simon~Verspeek,
Filip~Thiessen,
and~Gunther~Steenackers%
\thanks{Manuscript received 26 June 2026; revised 14 October 2026 and 20 November 2026; accepted 14 December 2026. This work was supported by the Research Foundation Flanders (FWO) under a Strategic Basic Research fellowship [1SB9825N] and by FWO under an Applied Biomedical Research grant with a Primary Social Goal [T001723N].}
\thanks{Warre Clarys, Jeroen Elegeert, Simon Verspeek, and Gunther Steenackers are with the InViLab Research Group, University of Antwerp, Antwerp, Belgium.}
\thanks{Roanne Van Steen and Filip Thiessen are with the Department of Plastic Surgery, University of Antwerp, Antwerp, Belgium.}
\thanks{Corresponding author: Warre Clarys, e-mail: warre.clarys@uantwerpen.be.}
\thanks{\copyright~2026 IEEE. Personal use of this material is permitted.
Permission from IEEE must be obtained for all other uses, in any current
or future media, including reprinting/republishing this material for
advertising or promotional purposes, creating new collective works,
for resale or redistribution to servers or lists, or reuse of any
copyrighted component of this work in other works.}
}

\markboth{Accepted for publication in IEEE Transactions on Instrumentation and Measurement \quad DOI: \href{https://doi.org/10.1109/TIM.2026.3768736}{10.1109/TIM.2026.3768736}}%
{Clarys \MakeLowercase{\textit{et al.}}: Anatomical--Functional Perforator Correspondence Measurement by Multimodal DIRT--CTA Fusion}

\maketitle

\begin{abstract}
Preoperative perforator assessment for deep inferior epigastric artery perforator (DIEP) flap reconstruction requires anatomical information on candidate vessels and functional information on superficial perfusion. Computed tomography angiography (CTA) provides anatomical perforator references, whereas dynamic infrared thermography (DIRT) captures the superficial rewarming response after controlled cooling. However, objective DIRT--CTA evaluation is challenging because thermographic hotspots and CTA perforator coordinates are related but non-identical measurands. This study presents a multimodal DIRT--CTA measurement framework that defines the measurand as the anatomical--functional correspondence between superficial DIRT rewarming centroids and CTA-derived perforator references. Both modalities were mapped into a shared umbilicus-centered metric coordinate system using time-of-flight (ToF)-assisted image scaling and evaluated with a predefined anatomical correspondence tolerance. In a prospective cohort of 20 patients, 83 CTA-derived perforators were included. At a 30~mm tolerance, accumulated delta-thresholding (ADT) achieved a mean patient-level sensitivity of 65.2\% (95\% CI, 53.8--76.8\%) and a mean CTA-supported hotspot fraction of 39.5\% (95\% CI, 31.7--48.1\%). The median patient-specific linking distance was 18.6~mm (95\% CI, 17.4--22.0~mm). Independent expert review of raw DIRT data followed by
point-in-region comparison with ADT segmentation yielded
concordant assessments in 75/83 evaluations (90.4\%). Specification-based ToF propagation yielded a maximum
standard scaling contribution of 0.187~mm across accepted
ADT links; geometric model differences and an assumed
origin-displacement scenario were evaluated separately. {The proposed framework converts thermographic hotspot visualization into a reproducible measurement output for interpreting DIRT in relation to CTA, not as a replacement for CTA.}
\end{abstract}


\section{Introduction}
\IEEEPARstart{P}{reoperative} perforator assessment is a central measurement task in deep inferior epigastric artery perforator (DIEP) flap breast reconstruction. In this procedure, lower-abdominal skin and subcutaneous tissue are transferred while preserving the rectus abdominis muscle, and flap viability depends on the selected perforator or perforator combination providing reliable vascular supply \cite{Myers2021,Rupra2025_CTAmeta,Oradan2024}. Because perforator anatomy varies substantially between patients and even between hemi-abdomens, inaccurate preoperative localization can prolong dissection, increase intraoperative uncertainty, and contribute to flap-related morbidity \cite{Wade2018,FitzgeraldOConnor2016,Phillips2008}. Modern DIEP planning therefore requires not only anatomical localization, but also reproducible measurement and interpretation of clinically relevant perforator information.

Computed tomography angiography (CTA) is widely used as the anatomical reference for DIEP flap planning because it provides high-resolution visualization of perforator location, caliber, branching pattern, intramuscular course, and venous communications \cite{AlonsoBurgos2006,Rozen2008,Phillips2008,Kim2025_CTAplanning}. CTA-based planning has been associated with reductions in operative time and, in some analyses, complication-related outcomes \cite{Wade2018,FitzgeraldOConnor2016,Rupra2025_CTAmeta}. However, CTA remains primarily anatomical: it does not directly measure the dynamic superficial perfusion response of the skin after vascular or thermal stimulation, requires ionizing radiation and iodinated contrast, and depends on the translation of radiological coordinates to the patient surface and surgical field \cite{Thiessen2019,Kiely2021,Bajus2023_CDUvsCTA}. Other modalities, including color Doppler ultrasonography, magnetic resonance angiography, contrast-enhanced ultrasound, and handheld Doppler, provide different trade-offs in spatial resolution, flow assessment, operator dependence, acquisition time, and workflow integration \cite{Cina2010,Kiely2021,Steenbeek2022,Bajus2023_CDUvsCTA,Oradan2024}. Perforator planning is therefore better regarded as a multimodal measurement problem than as a single-modality localization task.

Dynamic infrared thermography (DIRT) provides a functional, non-contact approach for observing the superficial thermal expression of perfusion. Infrared thermography measures emitted long-wave radiation from the skin surface, which is influenced by local heat transfer and cutaneous blood flow \cite{Ring2012,Lahiri2012,Bernard2013}. In DIRT, a controlled thermal challenge is applied and the subsequent rewarming sequence is recorded; early or persistent hotspots are interpreted as surface manifestations of underlying perforator-driven perfusion \cite{John2016,Thiessen2019,DeWeerd2009}. In DIEP flap reconstruction, DIRT has been investigated for preoperative perforator localization, intraoperative perfusion-zone assessment, and postoperative monitoring \cite{DeWeerd2009,Weum2016,Thiessen2020,Hennessy2020,Clarys2026_B}. Diagnostic studies and systematic reviews support the clinical potential of thermographic perforator mapping, but also show substantial methodological variability in cooling protocol, camera position, acquisition timing, image interpretation, and reference standard \cite{Pereira2018,Berner2021,VanDieren2024,Hennessy2020,Clarys2026_B}. Consequently, the reported measurement output is often a visually interpreted hotspot location rather than a formally defined anatomical--functional correspondence between a thermographic coordinate and an independently defined anatomical reference coordinate.

This distinction is essential because a DIRT hotspot and a CTA perforator annotation are related but non-identical measurands. CTA commonly defines the perforator at, or near, the anterior rectus sheath or along its intramuscular course, whereas DIRT measures a superficial skin-temperature response shaped by heat transport, subcutaneous vessel trajectory, local tissue thickness, and perfusion spread \cite{Weum2016,Tenorio2011,Sonda2022_Microsurgery}. Previous DIRT--CTA studies have therefore reported centimeter-scale spatial differences, and Weum \emph{et al.} observed that DIRT hotspots may be laterally displaced relative to CTA-defined fascial exit points \cite{Weum2016}. Interpreting this distance as pure localization error is misleading. In measurement terms, the quantity of interest is better defined as an anatomical--functional correspondence distance, with contributions from coordinate mapping, reference annotation, surface deformation, thermal diffusion, and physiological displacement.

Recent studies have compared thermographic perforator locations with CTA-derived anatomy, but the modalities have generally remained separate measurement representations. Thiessen \emph{et al.} standardized DIRT acquisition conditions, including cooling, camera configuration, and measurement setup, without defining a spatial DIRT--CTA fusion procedure \cite{Thiessen2020}. Meier \emph{et al.} used projected augmented reality to display DIRT hotspots on the abdominal surface; the projected hotspots were subsequently localized relative to the umbilicus, while CTA-derived perforator locations were measured separately using the same anatomical reference \cite{Meier2024}. Alberti \emph{et al.} similarly expressed thermographic hotspots and CTA/MRA perforator locations as offsets from an umbilicus-centered Cartesian reference and classified spatial correspondence using a predefined region around the thermographic hotspot \cite{Alberti2025_ThermoDevice}. These approaches enabled coordinate-based comparison between thermographic and radiological perforator locations, but the DIRT and radiological measurements remained separately derived coordinate sets used for subsequent matching. Extended-reality approaches summarized by Lacey \emph{et al.} primarily addressed visualization or projection of vascular anatomy for surgical localization \cite{Lacey2025_XRreview}, whereas Kleiss \emph{et al.} combined thermal imaging with other perfusion-imaging modalities without performing spatial DIRT--CTA perforator correspondence measurement \cite{Kleiss2024_PerfusionMulti}.

The proposed framework automates thermal-centroid extraction
and time-of-flight (ToF)-assisted metric mapping and combines the resulting
coordinates with independently annotated CTA references.
It specifies the assignment rule, patient-level coverage
and hotspot-support metrics, and their dependence on
detector choice and correspondence tolerance. Geometric
mapping and origin-placement sensitivity are evaluated
separately from anatomical--functional displacement.

This article is an extended version of our preliminary paper presented at the IEEE International Symposium on Medical Measurements and Applications (MeMeA) \cite{Clarys2026_MeMeA}. The present journal version expands the measurement framework with an enlarged clinical cohort, {structured uncertainty analysis}, detector operating-point comparison, radius sensitivity analysis, and quantitative characterization of missed CTA perforators and unsupported DIRT hotspots.

The main contributions of this work are:
\begin{itemize}
\item a computational multimodal fusion procedure that transforms DIRT-derived rewarming centroids and independently annotated CTA perforator references into a common patient-specific metric measurement space, enabling direct cross-modal distance measurement;
\item an explicit anatomical--functional measurand definition and structured uncertainty analysis that distinguish metric coordinate-mapping uncertainty from physiological and procedural displacement between the deeper CTA reference and superficial DIRT response;
\item bidirectional patient-level correspondence metrics that quantify both CTA perforator coverage and anatomical support of detected DIRT hotspots, together with detector operating-point comparison, linking-radius sensitivity analysis, quantitative characterization of unmatched outcomes, and clinical expert adjudication of the primary linking outputs.
\end{itemize}

\section{Materials and Methods}

\subsection{Study Design and Analysis Cohort}

\begin{figure*}[!t]
\centering
\includegraphics[width=\textwidth]{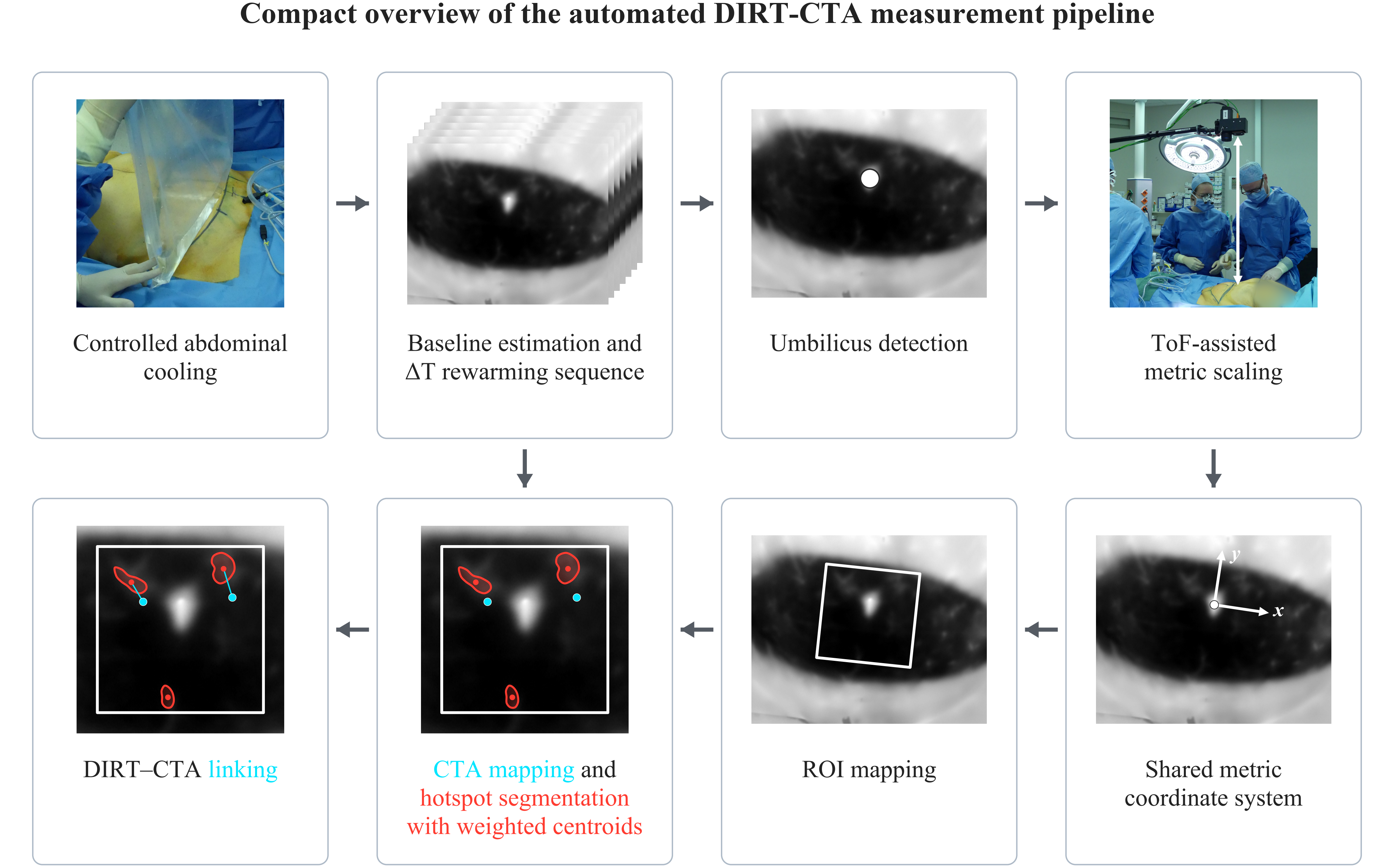}
\caption{DIRT–CTA measurement pipeline for quantifying anatomical–functional perforator correspondence in a shared metric coordinate system.}
\label{fig:measurement_pipeline}
\end{figure*}

This prospective study evaluated preoperative DIRT--CTA
correspondence in patients scheduled for DIEP flap breast
reconstruction. Figure~\ref{fig:measurement_pipeline}
summarizes the acquisition, metric mapping, hotspot
detection, and linking workflow.

Twenty adult patients scheduled for unilateral or bilateral DIEP flap reconstruction were included (mean age, 51.3~$\pm$~10.4 years; mean BMI, 27.1~$\pm$~3.2~kg/m$^2$). The study was approved by the local ethics committee under Belgian registration number B3002024000116, and all participants provided written informed consent.

\subsection{CTA Reference Annotation}

All patients underwent preoperative abdominal CTA according to the institutional DIEP flap planning protocol. Arterial-phase images were evaluated using standard multiplanar reconstructions with a slice thickness of approximately 0.6--1.0~mm. Candidate DIEP perforators were identified by a dedicated radiologist on multiplanar CTA reconstructions. For each perforator, the reference coordinate was defined as the projected location of the perforator at the level of the anterior rectus sheath, expressed relative to the umbilical reference point on CTA. Lateral and cranio-caudal offsets were recorded in millimeters in a standardized axial coordinate system and used as the anatomical reference for DIRT--CTA fusion. The radiological annotation was performed independently of the thermographic hotspot detection results.

When available, CTA perforators were assigned a qualitative radiological score. Positive scores indicated regular perforator candidates, whereas negative scores indicated narrow, less favorable candidates. Scores were not used for hotspot detection or linking but were retained for exploratory analysis of missed perforators. Only CTA perforators located within the predefined periumbilical region of interest (ROI) were included in the primary quantitative evaluation.

No repeated CTA annotation was performed in the present study. Therefore, inter- and intra-observer variability of CTA coordinate annotation could not be quantified and was treated as a residual reference-standard uncertainty.

\subsection{DIRT Acquisition}

DIRT was performed with the patient in supine position and the umbilicus centered in the thermal field of view. Before cooling, the abdominal region was uncovered and the patient remained at rest for approximately 15~min to allow thermal acclimatization. Measurements were acquired under controlled operating-room conditions with active ventilation and climate control. Ambient temperature was typically within the institutional operating-room range of approximately 18--23~\textdegree C, with relative humidity of approximately 50--65\%; these ranges describe conditions across measurements rather than fluctuations during individual acquisitions. Time-resolved environmental parameters were not recorded and were therefore treated as a residual environmental contribution in the uncertainty analysis.

Thermal sequences were acquired using a radiometric long-wave infrared camera (FLIR A655sc, Teledyne FLIR, USA), operating in the 7.5--14~\textmu m spectral range with a resolution of 640$\times$480 pixels and a thermal sensitivity {(NETD)} below 30~mK at 30~\textdegree C~\cite{FLIR_A655sc}. Camera emissivity was set to 0.98 for human skin. The camera was switched on before patient positioning and allowed to thermally stabilize. A non-uniformity correction (NUC) was performed before baseline acquisition, and automatic NUC remained enabled throughout recording to compensate detector-element offset non-uniformity~\cite{FLIR_ThermographyReference}. {The manufacturer does not provide a quantitative specification for post-NUC temporal radiometric stability.} No external blackbody reference or dedicated camera-stability recording was available. Consequently, short-term radiometric drift was not independently quantified. The analysis used relative temporal temperature changes, but this does not exclude drift-related effects on hotspot detection.

The thermal camera was mounted on a fixed overhead stand, positioned as perpendicular as possible to the abdominal surface, and operated at a camera-to-skin distance of 0.8--1.3~m. A rigidly coupled time-of-flight depth camera (ifm O3D303, ifm electronic, Germany) estimated the patient-specific camera-to-skin distance for metric scaling \cite{ifm_O3D303_2025}.

After baseline imaging, the abdominal skin was cooled for 2~min using a sterile bag filled with water at approximately 5~\textdegree C. The bag was positioned to cover the complete periumbilical ROI while avoiding folds, trapped air, or excessive local pressure. Immediately after removal of the cooling medium, rewarming
was recorded for 5~min at 3~Hz in all 20 patients, including
the 12 patients reported in our preliminary MeMeA
paper~\cite{Clarys2026_MeMeA}. The 50-Hz acquisition rate
reported in that paper was incorrect and reflected the
camera capability rather than the rate used for patient
recordings. The present analyses used the first 4~min
of each recording.

At 3~Hz, each of the first two 30-s persistence windows contains 90 frames, and each of the three subsequent 60-s windows contains 180 frames. These intervals evaluate localized rewarming
over tens of seconds; sub-second thermal transients
were not the target of this analysis.

Recordings were visually checked for gross patient motion, incomplete cooling coverage, and cooling-bag contact artifacts; those showing visible movement, loss of the abdominal field of view, or non-physiological thermal artifacts were rejected before analysis. No deformable motion correction was applied; residual respiratory motion, cooling-contact variability, and the short delay between cooling removal and the first valid frame were therefore considered part of the measurement uncertainty.

\subsection{Coordinate System, Metric Scaling, and Region of Interest}

As shown in Fig.~\ref{fig:measurement_pipeline}, CTA perforator coordinates and DIRT hotspot coordinates were expressed in a common patient-specific coordinate system centered on the umbilicus. In the CTA reference annotation, perforator positions were recorded as lateral and cranio-caudal offsets from the umbilicus. In the DIRT images, the umbilicus was detected automatically from the initial cooled frames by segmenting the cooled abdominal region and identifying the umbilicus as a localized warmer structure. A temperature-weighted centroid was used as the DIRT umbilical origin.

DIRT pixel coordinates were converted to millimeters using the horizontal field of view of the thermal camera and the patient-specific camera-to-skin distance estimated from the rigidly coupled ToF depth camera. The ToF camera was used for local depth-assisted scale estimation, not for full three-dimensional thermal--depth registration. In practice, a central ToF region corresponding approximately to the umbilical region in the thermal image was sampled, and the mean depth in this region was used as the patient-specific camera-to-skin distance. The millimeter-per-pixel scale was computed as
\begin{equation}
q = \frac{2h\tan(\theta/2)}{W_{\mathrm{px}}},
\label{eq:pixel_scale}
\end{equation}
where $q$ is the millimeter-per-pixel scale, $h$ is the camera-to-skin distance in millimeters, $W_{\mathrm{px}}=640$ is the thermal image width in pixels, and $\theta=25^\circ$ is the horizontal field of view.

In the present cohort, the camera-to-skin distance was 1028.1~mm on average, with a median of 1020.5~mm and a range of 964--1094~mm. This corresponded to an average scale of approximately 0.71~mm/pixel, with a range of 0.67--0.76~mm/pixel.

Perforator analysis was restricted to a fixed periumbilical ROI, motivated by anatomical and cadaveric studies showing that dominant DIEP perforators cluster around the umbilicus~\cite{GagnonBlondeel2006,Chawla2015}. Based on this evidence and the typical clinical DIEP flap harvest region, the ROI was implemented as a 150~mm $\times$ 150~mm search region around the detected umbilical origin, extending 75~mm to each side, 50~mm cranially, and 100~mm caudally. CTA perforators outside this predefined clinical search area were excluded from the primary evaluation.

The umbilical region was excluded from hotspot masks to avoid systematic detection of residual umbilical heat. In addition, a 5~mm periumbilical halo was used for stricter thresholding or exclusion, depending on the hotspot detection method.

The abdominal surface was approximated as locally planar within the periumbilical ROI, and the overhead camera was positioned as perpendicular as possible to the abdominal wall. Propagating camera-to-skin distance uncertainty to the mapped coordinates gives
\begin{equation}
u_{x,h} \approx |x|\frac{u_h}{h}, \qquad
u_{y,h} \approx |y|\frac{u_h}{h}.
\label{eq:depth_uncertainty}
\end{equation}
The manufacturer specifies a relative accuracy of $\pm4$~mm
for the O3D303. This specification was used in a
specification-based propagation model with an assumed
rectangular distribution, giving $u_h=4/\sqrt{3}$~mm. Using the smallest measured working distance in the cohort ($h=964$~mm), the resulting standard uncertainty was at most 0.18~mm in the lateral direction at $|x|=75$~mm and 0.24~mm in the caudo-cranial direction at $|y|=100$~mm. At the most distant ROI corner, $r_{\mathrm{ROI}}=\sqrt{75^2+100^2}=125$~mm, the corresponding radial contribution was
\begin{equation}
u_{r,h} \approx r_{\mathrm{ROI}}\frac{u_h}{h}
=125\frac{4/\sqrt{3}}{964}=0.30~\mathrm{mm}.
\end{equation}
Using the full $\pm4$~mm amplitude directly gives the
following coordinate-displacement bound within this model:
\begin{equation}
\Delta r_h \approx r_{\mathrm{ROI}}\frac{\Delta h}{h}
=125\frac{4}{964}=0.52~\mathrm{mm}.
\end{equation}
The modeled depth-scaling contribution was therefore
submillimetric; it does not constitute a complete uncertainty
budget for the sensor or the cross-modal correspondence.

To characterize curvature-related geometric effects,
patient-specific anterior abdominal skin envelopes were
reconstructed from the outer boundary of the segmented
subcutaneous fat within the 150~mm $\times$ 150~mm ROI.
Gaussian smoothing at a 1-mm scale preceded bridging of
the local 10-mm umbilical depression using a quadratic
envelope fitted over the surrounding 10--30-mm region.
The resulting surface was triangulated at 0.5-mm spacing.

Two complementary analyses were performed. First, a virtual
pinhole camera was positioned at the patient-specific mean
ToF distance, perpendicular to a least-squares fitted central
abdominal plane. Projected planar distances from the umbilicus
were compared with surface-geodesic distances.
Second, the existing planar hotspot and CTA coordinates
were lifted onto the reconstructed envelope at their
respective $(x,y)$ positions, and pairwise planar distances
were compared with exact polyhedral geodesic distances:
\begin{equation}
\Delta_{\mathrm{geom}}
=
d_{\mathrm{surface}}-d_{\mathrm{planar}}.
\label{eq:curvature_error}
\end{equation}
Endpoints were inserted into the mesh without changing the
surface geometry. This second analysis assessed the effect
of the distance metric; it did not reconstruct vascular
trajectories or provide full camera-to-surface registration.

Radial discrepancies were area-weighted within patients
and summarized with equal patient weighting for distances
of $\leq30$~mm, 30--50~mm, and $>50$~mm from the umbilicus.
The 30-mm many-to-one assignment was repeated for all 83 CTA references using the reconstructed surfaces. This supplementary analysis assessed the influence of surface geometry on the primary planar evaluation.

Residual contributors without repeated metric observations included umbilical-origin placement, CTA reference annotation, respiratory motion, thermal--depth alignment, cooling-contact variability, and hotspot-centroid repeatability. These terms were kept separate from the quantified geometric uncertainty to avoid unsupported numerical combination.

\subsection{Measurement Definition}

The primary measurand was the two-dimensional anatomical--functional correspondence between a superficial DIRT rewarming centroid and a CTA-derived perforator coordinate. The DIRT coordinate represents a skin-surface thermal response after controlled cooling, whereas the CTA coordinate represents an abdominal-wall anatomical reference. Their linking distance therefore combines residual coordinate-mapping uncertainty with physiological displacement between the deeper vessel and its superficial thermal expression. Accordingly, the linking radius was defined as an anatomical correspondence tolerance, not as a geometric localization-error bound.

\subsection{Structured Uncertainty Analysis}

The uncertainty analysis distinguished instrumental propagation,
geometric model discrepancy, and cohort variability~\cite{JCGM1002008}.
Let $\mathbf{H}$ denote the DIRT hotspot coordinate,
$\mathbf{C}$ the CTA reference coordinate, and
$d=\|\mathbf{H}-\mathbf{C}\|$. Because the camera distance
scales the DIRT coordinates while the CTA coordinates
remain fixed, the first-order ToF contribution is
\begin{equation}
u_{\mathrm{ToF}}(d)
=
\left|\mathbf{e}^{\mathsf T}\mathbf{H}\right|
\frac{u_h}{h},
\qquad
\mathbf{e}=\frac{\mathbf{H}-\mathbf{C}}{d}.
\label{eq:tof_link_uncertainty}
\end{equation}
Here, $u_h=4/\sqrt{3}$~mm follows from the assumed rectangular
representation of the relative-accuracy specification.
Curvature-related model differences were evaluated separately
and were not treated as calibrated standard uncertainties
of individual correspondence measurements.
For a fully specified measurement model, combined standard
uncertainty would be obtained from
$u_c^2=\mathbf{J}\boldsymbol{\Sigma}\mathbf{J}^{\mathsf T}$,
where $\mathbf{J}$ contains the input sensitivity coefficients
and $\boldsymbol{\Sigma}$ their covariance matrix.
Here, standard uncertainties and covariances were unavailable
for several procedural and reference-annotation inputs.
Moreover, the spatial dispersion of curvature corrections
does not represent repeated-measurement uncertainty.
Consequently, neither a complete numerical $u_c$ nor an
expanded uncertainty $U=k u_c$ could be supported by the
available data. Accordingly, a simple root-sum-square
combination of the entries in Table~\ref{tab:uncertainty_budget}
would incorrectly treat geometric model discrepancies,
robustness scenarios, and anatomical--functional displacement
as independent zero-mean input uncertainties. Numerical
propagated standard uncertainty was therefore reported only
for input quantities for which a defensible probabilistic
model was available. Patient-level confidence intervals,
standard deviations, and interquartile ranges describe
cohort variability.

Because repeated umbilical-origin placements were unavailable,
no repeatability-based standard uncertainty could be estimated;
an exploratory robustness analysis therefore assumed a 3~mm
translation radius. In 50,000 Monte Carlo iterations,
each patient's complete DIRT coordinate frame was independently
translated by a vector sampled uniformly over a disk of this
radius, and the full many-to-one linking procedure was repeated.
This scenario does not represent an empirically established
placement bound or a calibrated uncertainty interval.

\begin{table*}[!t]
\caption{Uncertainty treatment for the DIRT--CTA correspondence distance}
\label{tab:uncertainty_budget}
\centering
\scriptsize
\setlength{\tabcolsep}{3.0pt}
\renewcommand{\arraystretch}{0.95}
\begin{tabular}{p{0.16\textwidth}p{0.25\textwidth}p{0.31\textwidth}p{0.20\textwidth}}
\toprule
Component & Quantitative contribution & Evaluation and propagation & Treatment \\
\midrule
ToF depth scaling &
Median standard contribution to accepted linking distances:
0.067~mm; maximum: 0.187~mm.
At the most distant ROI coordinate: 0.30~mm &
First-order propagation using
(\ref{eq:tof_link_uncertainty}), with an assumed rectangular
representation of the manufacturer's relative-accuracy
specification &
Specification-based scaling contribution; not a complete
sensor uncertainty budget \\

Surface curvature &
ROI-wide radial discrepancy: mean 2.61~mm,
SD 2.06~mm, P95 absolute discrepancy 6.66~mm,
maximum 14.43~mm. For all 52 accepted links:
mean correction 0.28~mm, SD 0.33~mm,
P95 0.97~mm, maximum 1.24~mm &
CTA-derived surface modeling and exact polyhedral geodesic
distances; radial projection discrepancies and
hotspot--CTA distance corrections evaluated separately &
Descriptive geometric model differences;
not assigned as calibrated standard uncertainties \\

Umbilical-origin placement &
Assumed 3-mm translation radius &
50,000 Monte Carlo iterations with independent patient-specific
coordinate translations and complete re-linking &
Exploratory robustness scenario; not a measured uncertainty \\

Other residual contributors &
CTA annotation, respiratory motion, thermal--depth alignment, cooling-contact variability, radiometric stability, and hotspot-centroid repeatability &
No repeated metric observations were available to derive defensible standard uncertainties &
Reported as residual limitations; not numerically combined \\

Anatomical--functional displacement &
Patient- and perforator-dependent &
Physical separation between the deeper CTA reference and superficial DIRT response &
Part of the measurand, not instrumental uncertainty \\
\bottomrule
\end{tabular}
\end{table*}

\subsection{Hotspot Detection Methods}

Six hotspot detection methods were evaluated within the same DIRT--CTA correspondence framework (Table~\ref{tab:method_definitions}). ADT was the primary method because it incorporates temporal rewarming persistence and was intended to favor CTA-referenced coverage; the remaining deterministic methods characterized alternative sensitivity--selectivity operating points, while the two U-Net methods served as exploratory pseudo-label baselines rather than a standalone segmentation benchmark.

\begin{table*}[!t]
\caption{Hotspot Detection Methods Evaluated Within the DIRT--CTA Correspondence Framework}
\label{tab:method_definitions}
\centering
\begin{tabular}{p{0.13\textwidth}p{0.24\textwidth}p{0.26\textwidth}p{0.27\textwidth}}
\toprule
Abbreviation & Method name & Input representation & Detection principle \\
\midrule
ADT & Accumulated delta-thresholding & Temporal difference sequence & Adaptive thresholding with phase-wise persistence and temporal accumulation \\
TDT & Terminal-frame delta-thresholding & Final temporal difference frame & Adaptive thresholding of the final rewarming frame only \\
HADT & Hybrid absolute--delta thresholding & Final absolute frame and final delta frame & Pixel-wise overlap between absolute warmth and rewarming response \\
D-FCM & Delta fuzzy C-means & Final temporal difference frame & Unsupervised clustering of delta intensity values \\
SF U-Net & Single-frame U-Net & Final normalized thermal frame & 2D U-Net segmentation using a single-frame input \\
TC U-Net & Temporal-channel U-Net & Compressed temporal rewarming representation & 2D U-Net segmentation using multiple temporal descriptors \\
\bottomrule
\end{tabular}
\end{table*}

\subsubsection{Accumulated Delta-Thresholding}

For ADT, a baseline image was computed as the mean of the first 10 raw thermal frames, corresponding to 3.33~s at 3~Hz. For each frame $I_t$, a non-negative temporal difference image was computed as
\begin{equation}
\Delta I_t = \max\left(I_t - \bar{I}_{0:10}, 0\right).
\label{eq:delta_image}
\end{equation}
This representation suppresses static thermal structure and emphasizes localized post-cooling rewarming.

Within the ROI, candidate rewarming pixels were identified using an adaptive threshold
\begin{equation}
T_{\Delta} = \mu_{\Delta,\mathrm{ROI}} + 0.8\sigma_{\Delta,\mathrm{ROI}},
\label{eq:delta_threshold}
\end{equation}
where $\mu_{\Delta,\mathrm{ROI}}$ and $\sigma_{\Delta,\mathrm{ROI}}$ are the mean and standard deviation of the delta intensities inside the ROI. To reduce residual umbilical heat detections, pixels inside the 5~mm periumbilical halo were evaluated using a stricter threshold of $\mu_{\Delta,\mathrm{ROI}} + 1.5\sigma_{\Delta,\mathrm{ROI}}$.

Temporal persistence was evaluated phase-wise in five consecutive windows spanning the 4-min analysis period: 0--30, 30--60, 60--120, 120--180, and 180--240~s. Pixels had to exceed the adaptive threshold in at least 30\% of frames during the first window and 20\% of frames during each subsequent window. Existing mask layers were intersected with each phase mask, while newly appearing regions were added as candidate layers, retaining persistent early responses while allowing later-emerging hotspots.

The accumulated binary mask was post-processed using morphological closing followed by opening with a 5$\times$5 elliptical kernel. Connected components smaller than 4~mm$^2$ were discarded. For each remaining component, a temperature-weighted centroid was computed on the final raw thermal frame using
\begin{equation}
w(x,y) =
\left(
T(x,y) - T_{\min,\mathrm{component}}
\right)^{1.5}.
\label{eq:temperature_weight}
\end{equation}

{The final raw frame was selected to emphasize the late thermal response at a common endpoint of the 4-min analysis interval, while temporal accumulation defined the candidate regions. This choice was not validated as optimal: evolving spatial temperature distributions may shift centroids relative to temporal-average or peak-response weighting. These alternatives and their effects on localization accuracy were not evaluated.}

Fused connected regions were treated as one hotspot, whereas separated regions were retained as distinct hotspot candidates.

\subsubsection{Comparator Thresholding and Clustering Methods}

Terminal-frame delta-thresholding (TDT) was included to assess the added value of temporal accumulation. It used the same baseline, delta definition, thresholds, post-processing, component filtering, and centroid computation as ADT, but operated only on the final delta frame without temporal persistence or phase-wise accumulation.

Hybrid absolute--delta thresholding (HADT) combined absolute warmth with dynamic rewarming. The final raw frame was thresholded at $\mu+0.8\sigma$, bounded between the ROI mean plus 0.3~\textdegree C and the ROI maximum minus 0.5~\textdegree C, and intersected with the TDT final-frame delta mask. Regions satisfying both criteria were processed using the same component filtering and centroid computation as ADT.

Delta fuzzy C-means (D-FCM) was included as an unsupervised clustering baseline~\cite{Bezdek1984}. The input was the final non-negative delta frame, normalized to the range 0--1. Fuzzy C-means clustering was applied to one-dimensional delta-intensity values inside the ROI using five clusters, fuzzifier $m=2.0$, a maximum of 100 iterations, and a convergence criterion of $10^{-4}$. The cluster with the highest center was interpreted as the strongest rewarming class. Its pixels were retained as hotspot candidates, after which the umbilicus and 5~mm halo were excluded. Connected components smaller than 4~mm$^2$ were discarded, and hotspot centroids were computed using delta-weighted centroids with fallback to the geometric centroid when required.

\subsubsection{U-Net-Based Segmentation Baselines}

The U-Net methods were included only as exploratory pseudo-label-based baselines, because no independent manual pixel-wise hotspot annotations were available. The single-frame U-Net (SF U-Net) used the final normalized thermal frame as input, whereas the temporal-channel U-Net (TC U-Net) used a compressed multi-channel representation of the rewarming sequence, including delta, persistence, onset, peak-delta, and rank-based thermal descriptors.

Training labels were derived from algorithmic hotspot masks. SF U-Net labels were generated from final-frame absolute-temperature thresholding, whereas TC U-Net labels were generated using an ADT-like temporal delta-thresholding procedure. In both cases, label components were retained only when their weighted centroid was within 40~mm of a CTA reference point; if no component remained, a small circular label was placed around the CTA reference point. Consequently, the U-Net results should be interpreted as CTA-filtered pseudo-label operating points, not as evidence for independently supervised segmentation performance.

Evaluation was performed using patient-level leave-one-out cross-validation. In each fold, one patient was held out as the test case, and the remaining 19 patients were used for training, validation, probability-threshold selection, and hyperparameter selection. Both networks used the same 2D U-Net backbone with encoder--decoder skip connections, batch normalization, ReLU activations, dropout, and a combined focal binary cross-entropy and Tversky loss \cite{Ronneberger2015, Lin2017, Salehi2017}. Optimization used AdamW with learning-rate scheduling, class-imbalance weighting, and early stopping. Final binary masks were post-processed using the same minimum-area filtering and temperature-weighted centroid computation as the classical methods.

\subsection{Hotspot--Perforator Linking}

Let $p_i=(x_i,y_i)$ denote the coordinate of CTA perforator $i$ and $h_j=(x_j,y_j)$ the centroid of detected hotspot $j$, both expressed in millimeters relative to the umbilicus. The Euclidean hotspot--perforator distance was defined as
\begin{equation}
d_{ij} = \sqrt{(x_i-x_j)^2 + (y_i-y_j)^2}.
\end{equation}

A hotspot and CTA perforator were considered spatially compatible when $d_{ij} \leq r$, where $r$ is the linking radius. The main operating point was set to $r=30$~mm, consistent with the primary performance analysis. The radius was subsequently varied from 10 to 40~mm in 2.5~mm increments to evaluate threshold dependence.

The evaluation used a many-to-one nearest-neighbor rule: each hotspot was linked to its closest CTA perforator when $d_{ij}\leq r$. A hotspot could support at most one CTA perforator, whereas one CTA perforator could be supported by multiple hotspot components. This direction reflects the non-identical measurands: CTA provides a discrete anatomical reference, while DIRT measures a superficial thermal field that may be displaced, extended, or fragmented by the subcutaneous vessel trajectory, perfusion and heat spread, and segmentation. One-to-one matching can discard additional components of the same response or globally reassign an ambiguous hotspot to a more distant CTA target. Conversely, preventing one hotspot from supporting multiple CTA perforators avoids inflation of CTA-level sensitivity. Each CTA perforator was counted only once.

A CTA perforator was counted as detected if at least one hotspot was linked to it. A hotspot was counted as anatomically linked if it was assigned to a CTA perforator within the radius. The linking distance of a linked hotspot was defined as its distance to the closest assigned CTA perforator; for CTA-level distance reporting, the closest linked hotspot was used.

To isolate the assignment constraint, ADT linking at 30~mm was additionally evaluated using a radius-constrained Hungarian one-to-one assignment on the same coordinates. Euclidean distance was used for both rules; the Hungarian solution first maximized the number of feasible pairs and then minimized their total distance. Metrics and paired bootstrap differences were computed at the patient level using the primary analysis definitions.

\subsection{Clinical Expert Adjudication}

A clinician experienced in DIEP flap planning reviewed
the raw DIRT data without access to ADT masks, automated
links, or 30-mm linking circles and indicated clinically
plausible hotspot locations. The ADT segmentation was
subsequently overlaid on these annotations. Spatial
concordance was assessed by determining whether an
expert-indicated location fell within an ADT hotspot
component.

Comparisons were performed on a CTA-reference basis.
Positive concordance required the expert-indicated location
to fall within an ADT component assigned to the same CTA
reference. Negative concordance required both assessments
to identify no suitable correspondence for that reference.
The point-in-region criterion establishes agreement at
the component level, rather than exact centroid agreement;
it does not independently validate the vascular source
of the thermal response.

\subsection{Evaluation Metrics}

Performance was evaluated at the patient level to account for inter-patient variability in perforator anatomy and in the number of detected thermal hotspots. For each patient $k$, sensitivity was defined as the fraction of CTA-derived perforators within the ROI that were linked to at least one thermographic hotspot:
\begin{equation}
\mathrm{Sensitivity}_k =
\frac{N_{\mathrm{CTA,linked},k}}{N_{\mathrm{CTA,total},k}}.
\label{eq:sensitivity}
\end{equation}

The CTA-supported hotspot fraction was defined as the fraction of detected hotspots within the ROI that were anatomically supported by a CTA perforator:
\begin{equation}
\mathrm{Support}_k =
\frac{N_{\mathrm{hotspot,linked},k}}{N_{\mathrm{hotspot,total},k}}.
\label{eq:hotspot_support}
\end{equation}

Because CTA annotation was used as an anatomical reference for candidate perforators rather than as an exhaustive map of all superficial vascular heat sources, unlinked hotspots are referred to as unsupported hotspots rather than definitive false positives.

Results tables report arithmetic means of patient-level metrics, preventing patients with more CTA annotations or hotspots from dominating the estimates. Descriptive outcomes also included linked CTA perforators, total and unsupported hotspots, and hotspot--perforator linking distance.

Uncertainty in the primary patient-level metrics was quantified using 50,000 non-parametric bootstrap resamples of 20 patients with replacement. Percentile 95\% CIs were calculated for mean sensitivity and CTA-supported hotspot fraction and for the cohort median of patient-specific median linking distance. Method comparisons used patient-level mean paired differences with bootstrap 95\% CIs and exploratory Wilcoxon signed-rank tests, primarily versus ADT with targeted HADT--U-Net comparisons. Pairwise inference relied on CIs of paired differences; because of the limited exploratory cohort, no multiple-comparison correction was applied and emphasis was placed on effect magnitude and uncertainty.

\subsection{Quantitative Error Analysis}

Quantitative error analysis of ADT at 30~mm used geometric and detection-based descriptors derived from CTA coordinates, hotspot centroids, and component properties.

For each CTA perforator, radial distance from the umbilicus and ADT detection status at 30~mm were determined. The primary analysis compared within-patient mean radial distances of detected versus missed perforators using a Wilcoxon signed-rank test in patients containing both outcomes. Secondary pooled analyses used a Mann--Whitney $U$ test and Spearman correlation between radial distance and detection status; both were exploratory because they did not account for within-patient clustering.

To further characterize the radial dependence of detection performance, CTA perforators were grouped into three distance bins relative to the umbilicus: $\leq$30~mm, 30--50~mm, and $>$50~mm. For each bin, ADT sensitivity was computed at the patient level by including only patients with at least one CTA perforator in that bin. The mean and median bin-specific patient-level sensitivities were reported. A pooled perforator-level detection rate was also provided as a descriptive reference, but the patient-level values were used as the primary estimate to avoid dominance by patients with more CTA annotations.

For each missed CTA perforator, the distance to the nearest ADT hotspot was computed irrespective of whether that hotspot had been assigned to another CTA perforator by the nearest-neighbor linking rule. This analysis was used to distinguish missed perforators without nearby thermal activity from potential near-miss cases related to spatial displacement, assignment ambiguity, or the selected 30~mm linking radius. Missed CTA perforators were grouped according to whether the nearest ADT hotspot was located within 30~mm but not assigned to that CTA point, between 30 and 40~mm, or at least 40~mm away.

The influence of the qualitative CTA score on ADT detection was evaluated as an exploratory analysis. Detection rates were computed separately for negative-score and positive-score CTA perforators. In patients containing both score categories, patient-level sensitivities were compared using a Wilcoxon signed-rank test. CTA score was not used during hotspot detection or linking and was included only to assess whether missed detections were associated with the available radiological quality descriptor.

Unsupported ADT hotspots were analyzed using hotspot area and distance to the nearest CTA perforator. A hotspot was considered unsupported when it was not linked to any CTA perforator within the 30~mm radius. The areas of linked and unsupported hotspots were compared using a Mann--Whitney $U$ test. In addition, the proportion of linked and unsupported hotspots smaller than 40~mm$^2$ was computed to evaluate whether a simple minimum-area threshold could explain or reduce unsupported detections.

Continuous variables are reported as mean~$\pm$~standard deviation or median with interquartile range, depending on the context. Because of the limited cohort size and the exploratory nature of the error analysis, emphasis was placed on the patient-level paired analysis, while pooled perforator-level comparisons were considered secondary and descriptive; no correction for multiple comparisons was applied.

\section{Results}

\subsection{Analysis Cohort}

The final analysis cohort consisted of 20 patients and included 83 CTA-derived perforators within the evaluation set. This corresponded to 4.15~$\pm$~2.25 perforators per patient, with a median of 4 perforators per patient (IQR, 3--5; range, 2--10). Using ADT, 6.90~$\pm$~2.25 hotspots were detected per patient (median, 6.5; IQR, 5--8; range, 3--11).

\subsection{Primary DIRT--CTA Linking Performance}

\begin{figure}[!t]
\centering
\includegraphics[width=\columnwidth]{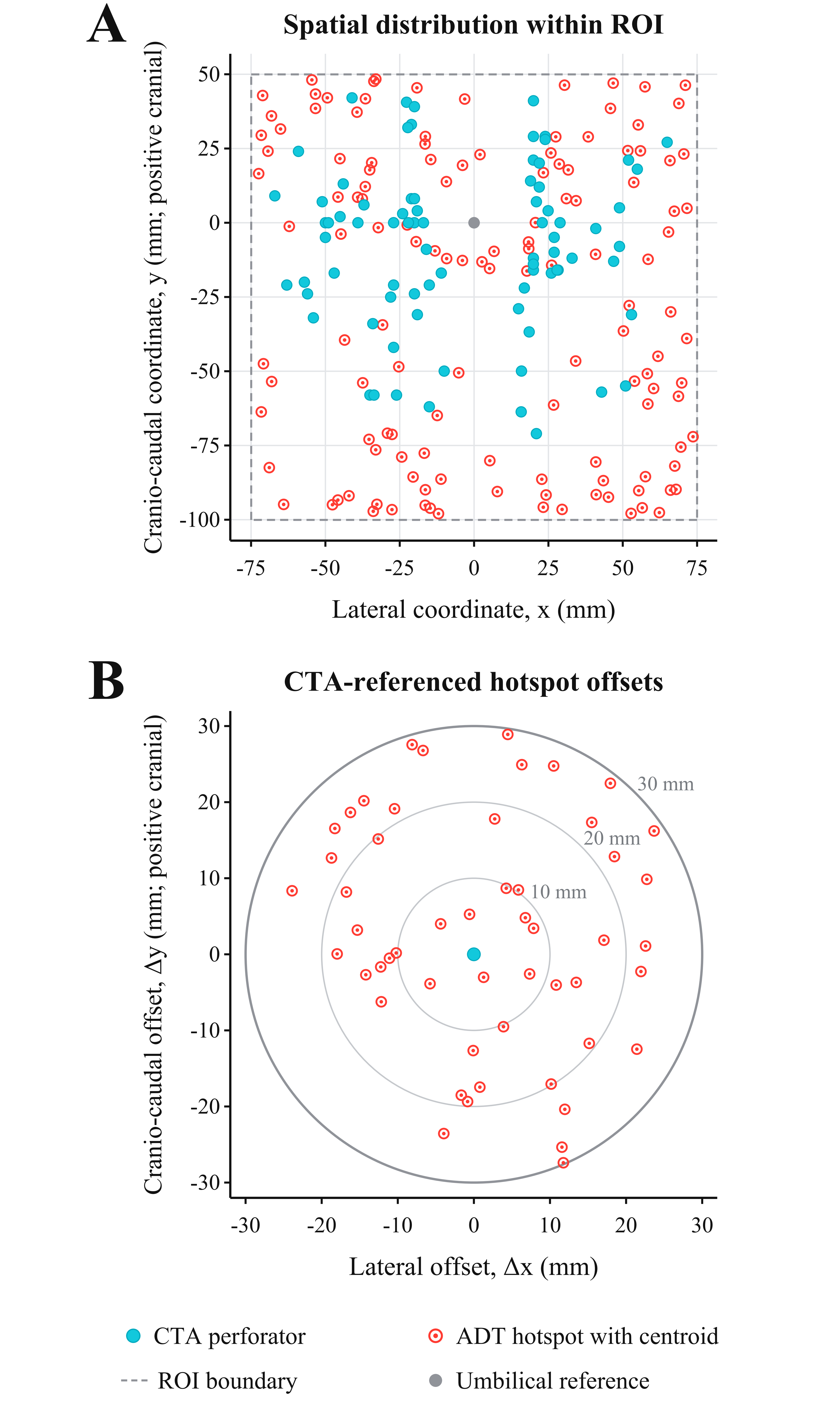}
\caption{Cohort-level spatial distribution of CTA perforators and ADT hotspot centroids within the ROI (A), with linked hotspot positions expressed relative to their assigned CTA reference (B). Accepted hotspot--CTA correspondences were broadly distributed around the anatomical reference, without an evident systematic directional offset.}
\label{fig:cohort_spatial_geometry}
\end{figure}

Using ADT at the 30~mm linking radius, the mean patient-level sensitivity was 65.2~$\pm$~27.0\% (95\% CI, 53.8--76.8\%), and the mean patient-level CTA-supported hotspot fraction was 39.5~$\pm$~19.2\% (95\% CI, 31.7--48.1\%). The corresponding medians across patients were 60.0\% for sensitivity (IQR, 40.0--100.0\%) and 36.4\% for CTA-supported hotspot fraction (IQR, 28.6--42.5\%). ADT resulted in 4.30~$\pm$~2.13 anatomically unsupported hotspots per patient and 2.45~$\pm$~1.05 linked CTA perforators per patient. The median of the patient-specific median linking distances was 18.6~mm (IQR, 16.4--22.4~mm; 95\% CI, 17.4--22.0~mm). The pooled ROI distributions and CTA-referenced offsets are shown in Fig.~\ref{fig:cohort_spatial_geometry}; accepted hotspot offsets span much of the 30~mm tolerance rather than clustering near zero. These values indicate that ADT captured a majority of CTA-referenced perforators for the average patient, while also producing additional thermographic hotspots that were not supported by CTA within the 30~mm correspondence tolerance.

The controlled assignment comparison produced nearly identical CTA coverage. Many-to-one linking associated 49/83 CTA perforators and 52/138 hotspots, whereas Hungarian one-to-one matching associated 50/83 CTA perforators and 50/138 hotspots. Mean patient-level sensitivity was 65.2\% versus 66.2\%, respectively, with a paired difference of +1.0 percentage point (95\% CI, 0.0--3.0). Mean CTA-supported hotspot fraction was 39.5\% versus 38.6\% (paired difference, $-0.9$ percentage point; 95\% CI, $-2.3$--0.0). Sensitivity was unchanged in 19/20 patients, and the median patient-specific linking distance was 18.61 versus 18.64~mm. Three CTA references were supported by two hotspot components under many-to-one linking.

As summarized in Table~\ref{tab:uncertainty_budget},
the specification-based ToF contribution to the 52 accepted
ADT linking distances had a median standard uncertainty
of 0.067~mm and a maximum of 0.187~mm.
The modeled radial coordinate contribution at the most
distant ROI corner was 0.30~mm.
These values represent the specification-based ToF scaling contribution only.
The bootstrap interval of 17.4--22.0~mm for the median
patient-specific linking distance describes cohort-level
sampling variability.

\begin{table*}[!t]
\caption{Distribution of ADT Outcomes at 30~mm Linking Radius}
\label{tab:adt_patient_distribution}
\centering
\begin{tabular}{lcccc}
\toprule
Outcome & Mean $\pm$ SD & Median [IQR] & 95\% CI & Range \\
\midrule
CTA perforators/patient & 4.15 $\pm$ 2.25 & 4.0 [3.0--5.0] & -- & 2--10 \\
Hotspots/patient & 6.90 $\pm$ 2.25 & 6.5 [5.0--8.0] & -- & 3--11 \\
Sensitivity (\%) & 65.2 $\pm$ 27.0 & 60.0 [40.0--100.0] & 53.8--76.8 & 25.0--100.0 \\
CTA-supported hotspots (\%) & 39.5 $\pm$ 19.2 & 36.4 [28.6--42.5] & 31.7--48.1 & 10.0--80.0 \\
Unsupported hotspots/patient & 4.30 $\pm$ 2.13 & 4.5 [2.8--5.3] & -- & 1--9 \\
Median linking distance (mm) & -- & 18.6 [16.4--22.4] & 17.4--22.0 & 5.2--28.7 \\
\bottomrule
\end{tabular}
\end{table*}

\subsection{Clinical Expert Adjudication}

All 83 CTA-derived perforators underwent clinical expert adjudication. At the predefined 30~mm operating point, the automated procedure linked 49/83 CTA perforators (59.0\%). Independently, the expert identified a suitable DIRT hotspot correspondence for 47/83 perforators (56.6\%), whereas no suitable hotspot was identified for 36/83 (43.4\%).

{Overall case-wise agreement between the automated and expert assessments was observed in 75/83 evaluations (90.4\%), comprising both concordant identification and concordant absence of a suitable correspondence.} In 44 cases (53.0\%), both assessments selected the same CTA--hotspot correspondence, while in 31 cases (37.3\%), neither identified a suitable correspondence. Eight cases (9.6\%) were discordant: in five cases (6.0\%), the automated procedure generated a correspondence for which the expert identified no suitable hotspot, whereas in three cases (3.6\%), the expert identified a suitable hotspot but the automated procedure generated no link. No case involved selection of different hotspots by both assessments.

\begin{table}[!t]
\caption{Clinical Expert Adjudication of ADT Correspondence}
\label{tab:expert_adjudication}
\centering
\begin{tabular}{lcc}
\toprule
CTA-level outcome & $n$ & \% \\
\midrule
Same hotspot correspondence & 44 & 53.0 \\
Neither assessment identified a correspondence & 31 & 37.3 \\
Algorithm link; expert found no suitable hotspot & 5 & 6.0 \\
Expert hotspot; algorithm generated no link & 3 & 3.6 \\
Different hotspots selected & 0 & 0.0 \\
\midrule
Total & 83 & 100.0 \\
\bottomrule
\end{tabular}
\end{table}

\subsection{Patient Dependence of ADT Performance}

The ADT results showed substantial patient-to-patient variability (Table~\ref{tab:adt_patient_distribution}). Patient-level sensitivity ranged from 25.0\% to 100.0\%; 14 of 20 patients reached a sensitivity of at least 50\%, 8 of 20 reached at least 75\%, and 6 of 20 had all CTA perforators linked to at least one DIRT hotspot. No patient had zero linked CTA perforators. The CTA-supported hotspot fraction showed a similarly broad range, from 10.0\% to 80.0\%, reflecting differences in the number of additional thermographic hotspots generated by the detector.

Part of this variability was associated with the number of CTA perforators annotated in a patient. The number of CTA perforators per patient showed a negative, but not statistically significant, association with patient-level sensitivity (Spearman $\rho=-0.41$, $p=0.069$). In contrast, it was significantly positively associated with patient-level CTA-supported hotspot fraction ($\rho=0.67$, $p=0.001$). This indicates that the number of anatomical reference points influenced hotspot-level anatomical support more strongly than CTA-level sensitivity. Because of the limited cohort size, these correlations should be interpreted as exploratory indicators of patient dependence rather than as definitive predictors.

\begin{figure}[!t]
\centering
\includegraphics[width=\columnwidth]{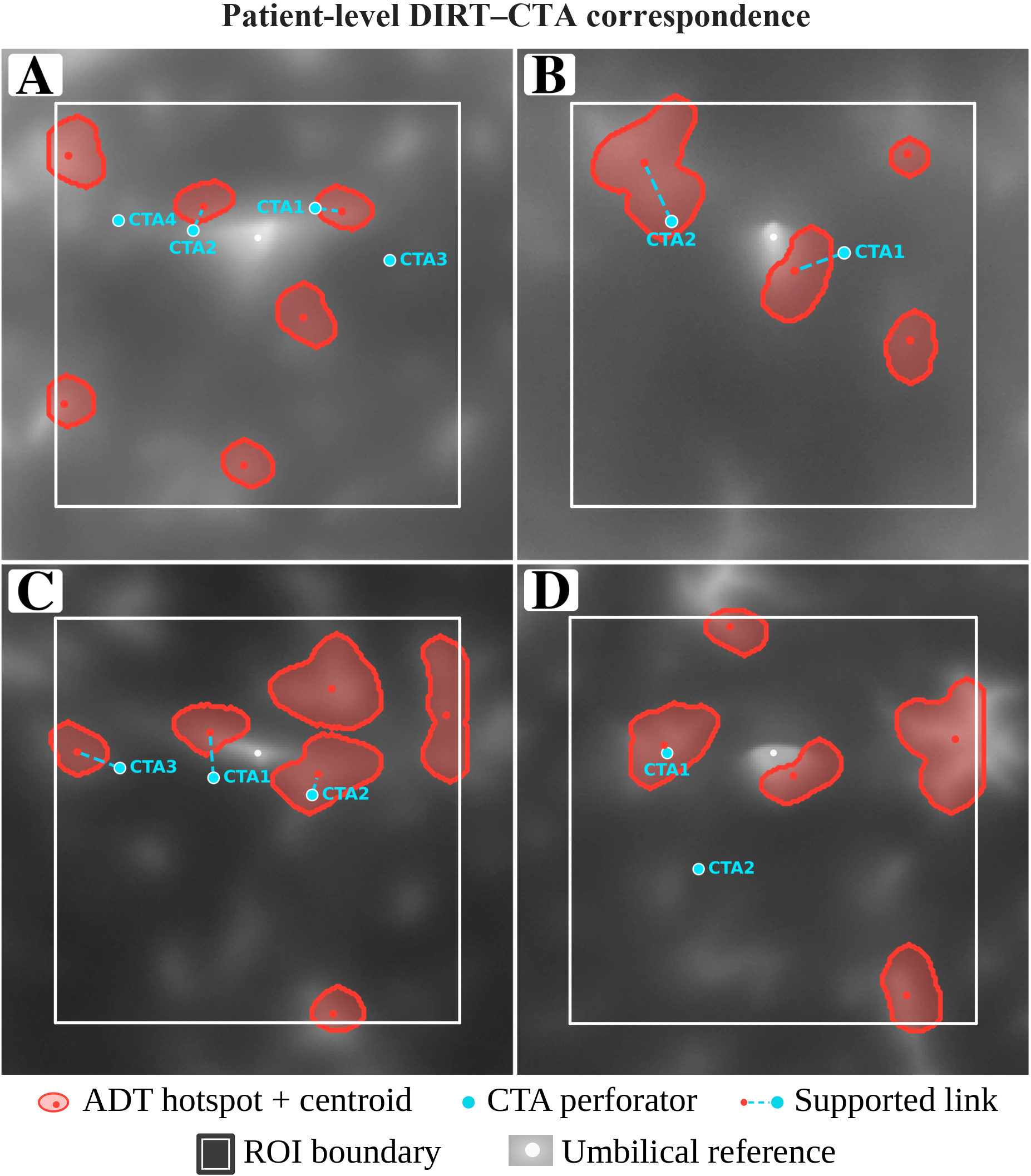}
\caption{Representative patient-level DIRT--CTA fusion outputs obtained with ADT at the predefined 30~mm anatomical correspondence tolerance. Panels A--D show examples selected to illustrate inter-patient variability in the number and spatial distribution of CTA-derived perforators, ADT hotspot components, accepted hotspot--CTA links, and unlinked candidates.}
\label{fig:representative_cases}
\end{figure}

Figure~\ref{fig:representative_cases} illustrates the coexistence
of accepted links, unlinked CTA references, and unsupported
hotspots within individual patients.

\subsection{Hotspot Detection Method Comparison}

Table~\ref{tab:method_comparison} summarizes the patient-level
correspondence performance of the six hotspot detectors at
the 30-mm linking radius. ADT served as the primary method,
while the comparators characterized alternative
sensitivity--support profiles within the same measurement
framework. Among the deterministic methods, ADT achieved
the highest mean patient-level sensitivity (65.2\%;
95\% CI, 53.8--76.8\%). HADT and D-FCM showed higher mean
CTA-supported hotspot fractions but lower mean sensitivity.
TC U-Net achieved the highest mean hotspot support
(71.7\%; 95\% CI, 60.6--82.6\%) and the lowest unsupported
hotspot burden (1.10 per patient). The U-Net results remain
exploratory because training used CTA-filtered pseudo-labels
rather than independent manual annotations. Paired
comparisons below assess the uncertainty of these observed
differences.

\begin{table*}[!t]
\caption{Patient-Level Correspondence Performance of Hotspot Detection Methods at 30~mm Linking Radius}
\label{tab:method_comparison}
\centering
\small
\begin{tabular}{lccccc}
\toprule
Method & Sens. [95\% CI] & CTA support [95\% CI] & Hotspots & Unsupported & Median dist. \\
& (\%) & (\%) & /patient & /patient & [IQR] (mm) \\
\midrule
ADT & 65.2 [53.8--76.8] & 39.5 [31.7--48.1] & 6.90 & 4.30 & 18.6 [16.4--22.4] \\
TDT & 61.7 [50.8--72.8] & 38.2 [30.8--46.3] & 7.15 & 4.40 & 18.8 [14.2--23.1] \\
HADT & 56.9 [44.2--69.6] & 48.3 [38.4--58.1] & 5.30 & 2.80 & 18.4 [13.9--22.1] \\
D-FCM & 55.8 [43.7--67.8] & 44.9 [35.6--54.4] & 7.95 & 4.35 & 17.8 [14.1--20.3] \\
SF U-Net & 46.6 [35.5--58.2] & 63.8 [48.5--78.3] & 4.15 & 2.05 & 18.1 [12.5--24.4] \\
TC U-Net & 49.7 [38.8--61.7] & 71.7 [60.6--82.6] & 3.15 & 1.10 & 17.8 [14.7--20.4] \\
\bottomrule
\end{tabular}
\end{table*}

The method-specific confidence intervals in Table~\ref{tab:method_comparison} quantify uncertainty in the mean performance of each detector and were not used for pairwise inference. Paired patient-level comparisons showed that TDT and D-FCM did not differ clearly from ADT in either sensitivity or CTA-supported hotspot fraction, with all corresponding paired 95\% confidence intervals including zero (Wilcoxon $p\geq0.107$). HADT had 8.3 percentage points lower sensitivity than ADT (95\% CI, $-21.5$ to $+3.6$; $p=0.260$), for which the confidence interval included zero, but had 8.7 points higher CTA-supported hotspot fraction (95\% CI, $+1.6$ to $+15.7$; $p=0.031$).

The U-Net baselines showed larger paired differences relative to ADT. SF U-Net had 18.6 percentage points lower sensitivity (95\% CI, $-30.4$ to $-7.8$; $p=0.010$) and 24.3 points higher CTA-supported hotspot fraction (95\% CI, $+11.0$ to $+38.2$; $p=0.004$). TC U-Net similarly had 15.5 points lower sensitivity (95\% CI, $-28.3$ to $-2.9$; $p=0.034$) and 32.2 points higher CTA-supported hotspot fraction (95\% CI, $+21.6$ to $+43.2$; $p<0.001$). Thus, both differences relative to ADT were supported by paired confidence intervals excluding zero.

Direct comparison with HADT refined this interpretation. SF U-Net had 10.3 percentage points lower sensitivity than HADT (95\% CI, $-22.3$ to $+1.8$; $p=0.088$), and TC U-Net had 7.3 points lower sensitivity (95\% CI, $-21.0$ to $+8.3$; $p=0.182$); both confidence intervals included zero. In contrast, CTA-supported hotspot fraction was 15.5 points higher for SF U-Net (95\% CI, $+2.6$ to $+28.9$; $p=0.049$) and 23.5 points higher for TC U-Net (95\% CI, $+10.7$ to $+36.3$; $p=0.006$), with both confidence intervals excluding zero. The comparison therefore supports a detector-dependent sensitivity--selectivity trade-off: the U-Net operating points were consistently more selective, whereas the evidence for lower sensitivity was clear relative to ADT but not when compared directly with HADT.

\subsection{Effect of Linking Radius}

\begin{figure}[!t]
\centering
\includegraphics[width=\columnwidth]{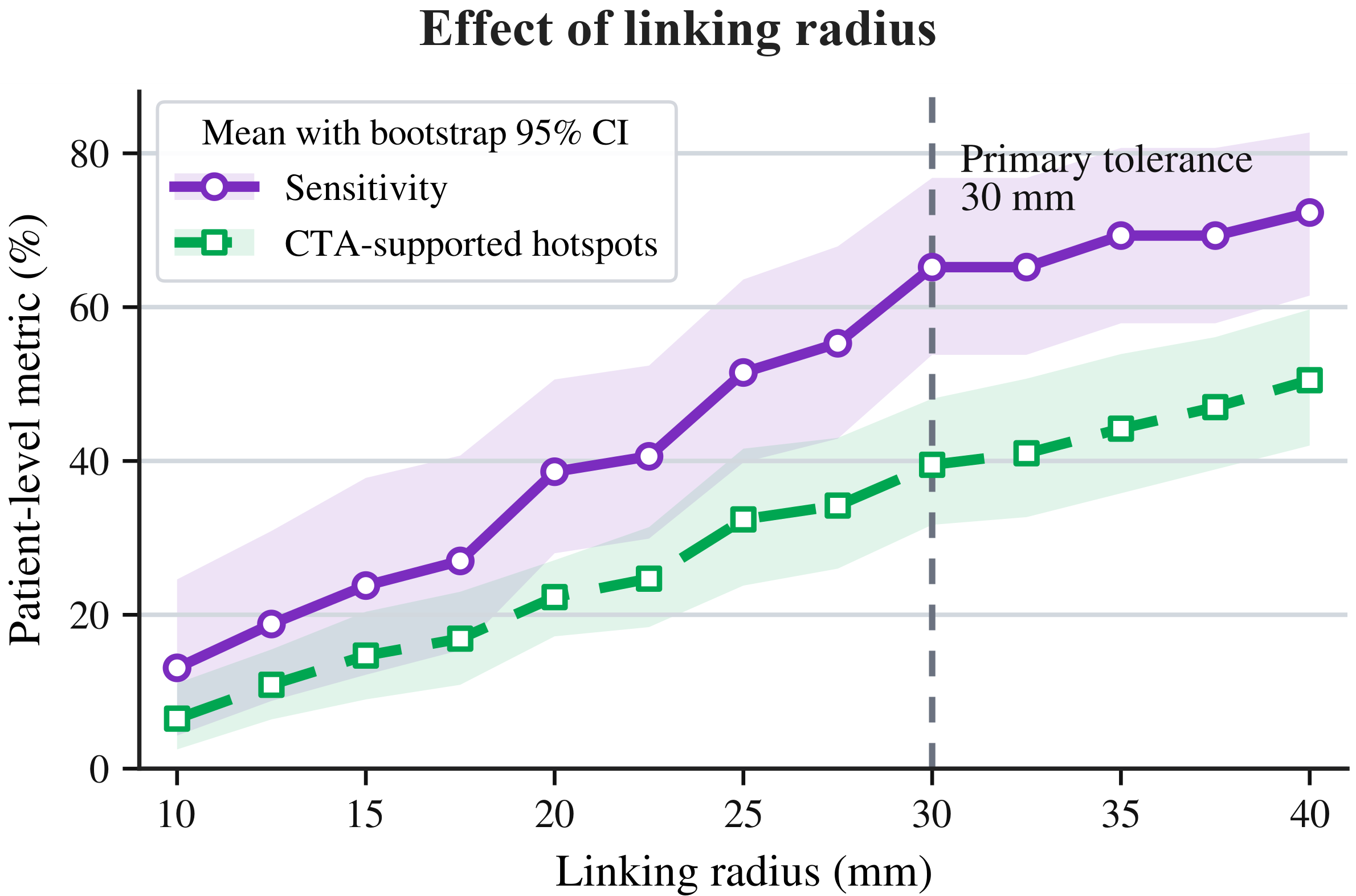}
\caption{Effect of the anatomical linking radius on ADT performance. Solid curves show mean patient-level sensitivity and CTA-supported hotspot fraction across the cohort, and shaded bands indicate patient-level bootstrap 95\% confidence intervals. The dashed vertical line marks the predefined 30~mm primary anatomical correspondence tolerance.}
\label{fig:radius_sensitivity}
\end{figure}

The influence of the anatomical linking radius on ADT performance is summarized in Fig.~\ref{fig:radius_sensitivity}. Mean patient-level sensitivity increased from 13.1\% (95\% CI, 4.3--24.6\%) at 10~mm to 65.2\% (95\% CI, 53.8--76.8\%) at 30~mm. The CTA-supported hotspot fraction showed a similar radius-dependent increase, from 6.5\% (95\% CI, 2.5--11.1\%) at 10~mm to 39.5\% (95\% CI, 31.7--48.1\%) at 30~mm. The largest gain occurred over the intermediate radius range, where sensitivity increased from 27.0\% at 17.5~mm to 65.2\% at 30~mm. The final increase from 27.5 to 30~mm still produced a measurable sensitivity gain of 9.9 percentage points (95\% CI, 3.3--17.8 percentage points; Wilcoxon $p=0.027$).

The radius analysis was consistent with using 30~mm as the primary anatomical correspondence tolerance. Compared with 30~mm, a 25~mm radius reduced sensitivity by 13.7 percentage points (95\% CI, 6.0--22.2 percentage points; Wilcoxon $p=0.011$) and CTA-supported hotspot fraction by 7.2 percentage points (95\% CI, 3.8--10.6 percentage points; $p=0.005$), indicating that smaller radii excluded a substantial number of plausible DIRT--CTA correspondences. In contrast, increasing the radius from 30 to 32.5~mm did not improve sensitivity, although the CTA-supported hotspot fraction increased slightly because additional hotspot components were accepted as anatomically supported. A more permissive 40~mm tolerance increased sensitivity to 72.3\% (95\% CI, 61.5--82.7\%) and the CTA-supported hotspot fraction to 50.5\% (95\% CI, 42.0--59.7\%), but this increase reflects relaxation of the anatomical correspondence criterion rather than improved localization accuracy. Therefore, the predefined 30~mm tolerance was retained as the primary operating point.

\subsection{Quantitative Error Analysis}

\begin{figure}[!t]
\centering
\includegraphics[width=\columnwidth]{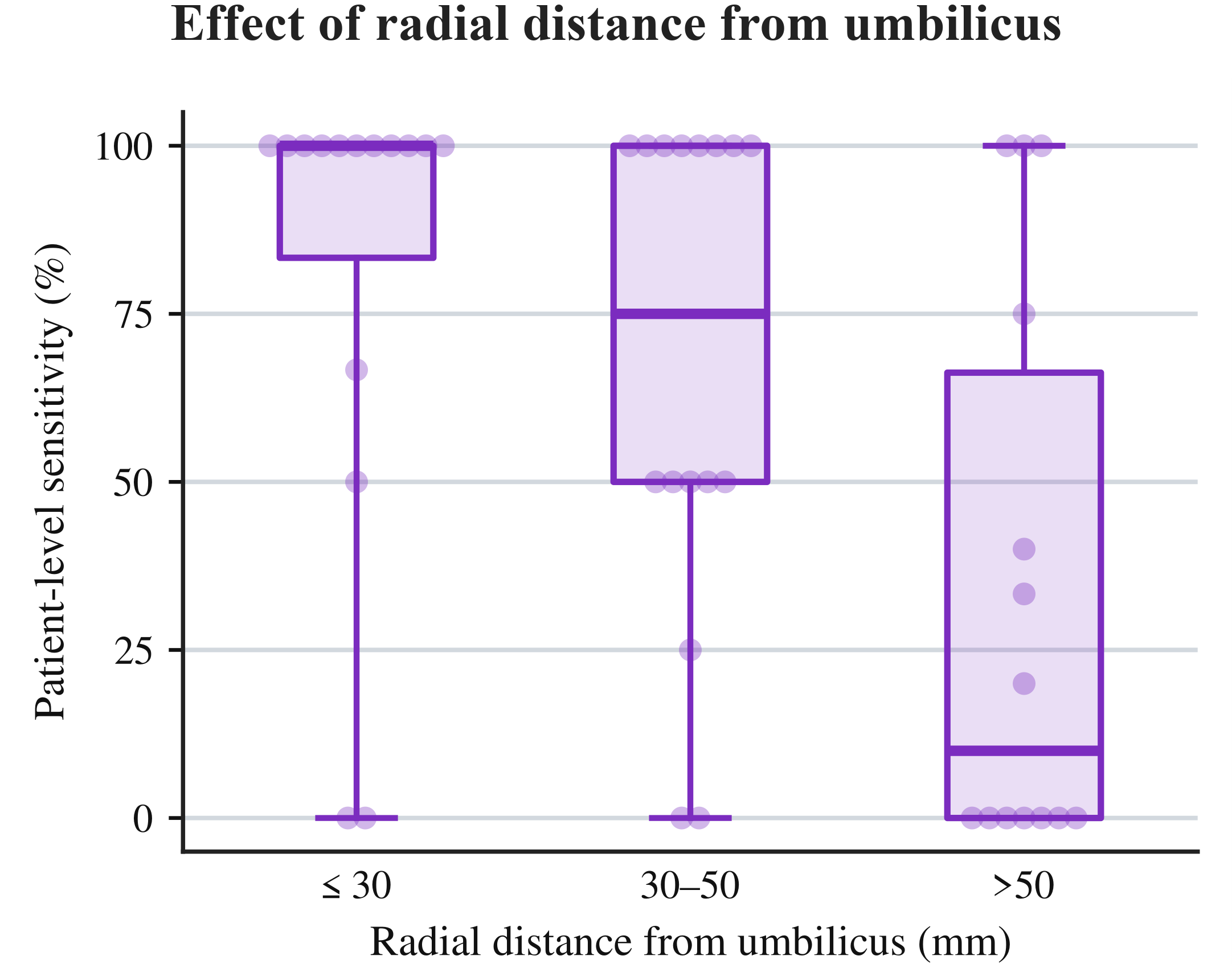}
\caption{Patient-level ADT sensitivity as a function of radial distance from the umbilicus. Each point represents the sensitivity of one patient within the corresponding radial-distance bin, including only patients with at least one CTA perforator in that bin. The three bins contained 15 patients and 25 CTA perforators for $\leq$30~mm, 16 patients and 30 CTA perforators for 30--50~mm, and 14 patients and 28 CTA perforators for $>$50~mm.}
\label{fig:radial_distance_sensitivity}
\end{figure}

At the 30~mm operating point, ADT missed 34 of 83 CTA-derived perforators and produced 86 unsupported hotspots. Missed CTA perforators were predominantly located more peripherally. In the primary patient-level paired analysis, missed perforators were on average 11.8~mm farther from the umbilicus in patients with both detected and missed perforators (Wilcoxon signed-rank test, $p=0.035$). Consistent with this finding, the secondary pooled perforator-level analysis showed median radial distances of 35.1~mm [IQR, 25.1--49.9~mm] for detected and 51.2~mm [IQR, 38.9--65.2~mm] for missed perforators (Mann--Whitney $U$ test, $p=0.0016$); this pooled comparison does not account for within-patient clustering. Radial distance was negatively associated with ADT detection status (Spearman $\rho=-0.35$, $p=0.0012$). The radial-bin analysis confirmed this trend (Fig.~\ref{fig:radial_distance_sensitivity}): mean patient-level sensitivity decreased from 81.1\% within 30~mm of the umbilicus to 67.2\% at 30--50~mm and 33.5\% beyond 50~mm, while the corresponding median sensitivities decreased from 100\% to 75\% and 10\%. Thus, ADT detection was strongest in the central periumbilical region and declined substantially for more peripheral CTA perforators.

Across the predefined ROI, the mean signed radial
surface-minus-planar discrepancy was 2.61~mm
(SD, 2.06~mm), with a 95th-percentile absolute discrepancy
of 6.66~mm and a maximum of 14.43~mm.
For radial distances of $\leq30$~mm, 30--50~mm, and
$>50$~mm, the mean discrepancies were 1.27, 1.49,
and 3.23~mm, respectively; the corresponding
95th-percentile absolute discrepancies were
3.24, 3.29, and 7.60~mm.

For all 52 surface-evaluable hotspot--CTA pairs accepted
by the planar 30-mm rule, the mean distance correction
was 0.28~mm (SD, 0.33~mm), with a 95th percentile
of 0.97~mm and a maximum of 1.24~mm.
Surface-aware re-linking changed two hotspot assignments.
One hotspot crossed the acceptance threshold
(29.81~mm planar versus 30.58~mm surface-geodesic),
while its CTA reference remained supported by another
hotspot. A second hotspot switched between two nearby
CTA references, making one additional CTA reference
supported. This reference was in the 30--50-mm radial bin.
No CTA detection classification changed beyond 50~mm.

Under the assumed 3-mm coordinate-translation scenario,
50,000 Monte Carlo iterations yielded a mean patient-level
sensitivity of 62.8\%, with a central 95\% simulation interval
of 58.3--66.2\%, compared with 65.2\% without translation.
These results quantify sensitivity to the selected displacement
scenario rather than the actual magnitude or distribution
of origin-placement error.

The qualitative CTA score did not explain missed detections. ADT detected 12 of 22 negative-score perforators (54.5\%) and 37 of 61 positive-score perforators (60.7\%). In the 10 patients containing both score categories, patient-level sensitivity did not differ significantly between negative- and positive-score perforators (Wilcoxon signed-rank test, $p=0.594$). Peripheral location was therefore more informative than the available qualitative CTA score.

Unsupported hotspots were not explained by small-area artifacts alone. ADT generated 86 unsupported hotspots, with a median area of 250.3~mm$^2$ [IQR, 78.6--510.0~mm$^2$] (Table~\ref{tab:area-characteristics}). Linked hotspots were larger, with a median area of 364.0~mm$^2$ [IQR, 136.6--781.2~mm$^2$] (Mann--Whitney $U$ test, $p=0.032$). Unsupported hotspots were also generally distant from CTA perforators, with a median nearest-CTA distance of 55.7~mm [IQR, 44.0--82.8~mm]. Only 15.1\% of unsupported hotspots were smaller than 40~mm$^2$, compared with 5.8\% of linked hotspots, indicating that a simple global area threshold would remove only a minority of unsupported detections.

\begin{table}[!t]
\caption{Area Characteristics of Linked and Unsupported ADT Hotspots}
\label{tab:area-characteristics}
\centering
\begin{tabular}{lcc}
\toprule
Hotspot category & n & Median area [IQR] \\
& & (mm$^2$) \\
\midrule
Linked hotspot & 52 & 364.0 [136.6--781.2] \\
Unsupported hotspot & 86 & 250.3 [78.6--510.0] \\
\bottomrule
\end{tabular}
\end{table}

\section{Discussion}

This study presented a multimodal DIRT--CTA framework for
anatomical--functional correspondence measurement in DIEP
flap planning. The framework combines thermographic hotspot
extraction, metric coordinate mapping, and explicit linking
criteria to produce patient-level correspondence outputs.
At the 30-mm operating point, ADT achieved mean patient-level
CTA coverage of 65.2\% and hotspot support of 39.5\%,
demonstrating both correspondence with anatomical references
and a substantial burden of additional unsupported hotspots.

The distinction between the modality-specific measurements
is essential to interpreting these results. CTA represents
a perforator reference at the anterior rectus sheath,
whereas DIRT represents a superficial thermal response
after cooling. Their linking distance therefore reflects
anatomical--functional displacement together with residual
coordinate-mapping effects, rather than pure geometric
localization error. The centimeter-scale offsets shown
in Fig.~\ref{fig:cohort_spatial_geometry} must be interpreted
within this cross-modal measurement definition.

The preliminary MeMeA framework \cite{Clarys2026_MeMeA} included both primary and
secondary hotspots, producing 163 candidates in 12 patients
(13.58 per patient), compared with 138 ADT hotspots in the
present 20-patient cohort (6.90 per patient). The larger
candidate set provided more opportunities for CTA matching:
the conference analysis linked 39/46 CTA references (84.8\%),
while only 39/163 hotspots (23.9\%) were linked. The present
analysis linked 49/83 CTA references (59.0\%) and supported
52/138 hotspots (37.7\%) under the many-to-one rule.
These pooled results illustrate a coverage--support trade-off:
fewer hotspot candidates were accompanied by lower CTA
coverage but a higher proportion of anatomically supported
hotspots.

The assignment constraint had little effect on CTA coverage
within the present dataset: many-to-one and distance-based
Hungarian matching yielded mean patient-level sensitivities
of 65.2\% and 66.2\%, respectively, with unchanged coverage
in 19/20 patients. The cross-publication difference therefore
cannot be attributed primarily to this constraint. Comparison
also requires caution because the cohort was expanded and
the conference hotspot-support metric was restricted by
one-to-one assignment~\cite{Clarys2026_MeMeA}.

The uncertainty analysis distinguished specification-based
scaling propagation, geometric model differences, and
cohort variability. The modeled ToF contribution was small
(maximum standard contribution across accepted links,
0.187~mm), but this does not establish a complete
cross-modal uncertainty budget. Surface corrections among
all 52 accepted links were also small relative to the
30-mm tolerance (maximum, 1.24~mm), although two hotspot
assignments and one CTA detection classification changed.
The assumed 3-mm origin-translation scenario quantified
sensitivity to a selected displacement model, rather than
measured placement uncertainty. Annotation, motion,
alignment, radiometric stability, and centroid repeatability
remain unquantified contributors.

The effect of radiometric drift on hotspot localization
could not be quantified for the present acquisitions.
For a fixed segmented component, a spatially uniform
temperature offset cancels in the centroid weighting term
$[T(x,y)-T_{\min,\mathrm{component}}]^{1.5}$.
This invariance does not establish robustness of the complete
detection procedure: temporal drift may affect the rewarming
signal or segmentation, and spatially non-uniform drift
may additionally affect centroid location.
Thermal stabilization and NUC were implemented, but their
residual effectiveness was not independently measured.

The detector comparison should be interpreted as an operating-point analysis rather than evidence of uniform superiority. ADT favored CTA-referenced coverage, whereas the U-Net operating points were more selective. Relative to ADT, both U-Net baselines showed lower sensitivity and higher CTA-supported hotspot fractions; relative to HADT, the support advantage remained clear while the sensitivity differences were uncertain. The U-Net results remain exploratory because training used CTA-filtered pseudo-labels rather than independent manual annotations.

The linking-radius analysis demonstrates that correspondence
performance depends on the selected anatomical tolerance.
Smaller radii excluded more hotspot--CTA pairs, whereas
larger radii increased coverage and hotspot support by
accepting more distant candidates. These increases reflect
relaxation of the correspondence criterion rather than
improved localization accuracy.

The predefined 30-mm radius was retained as the primary
operating point, but should not be interpreted as a
geometric error bound or a clinically validated diagnostic
threshold. Reporting the full radius-sensitivity curve
makes this dependence explicit and allows the primary
results to be interpreted alongside stricter and more
permissive correspondence criteria.

Blinded expert review of the raw DIRT data provided a
clinical assessment independent of the ADT display.
Agreement was observed in 75/83 evaluations (90.4\%),
comprising 44 positive and 31 negative concordant assessments.
Positive concordance required the expert-indicated hotspot
location to fall within an ADT component linked to the
same CTA reference. These findings support spatial agreement between clinical
interpretation and ADT segmentation, but do not independently
establish vascular source identity or clinical diagnostic accuracy.

The quantitative error analysis indicated that missed CTA
perforators were more peripheral, whereas unsupported hotspots
were not explained by small-area artifacts alone.
Although geometric discrepancies increased toward the ROI edge, surface-aware re-linking produced no CTA reclassification beyond 50~mm. These findings suggest that curvature alone does not explain the reduced peripheral sensitivity.
Local thermal expression, detector behavior, procedural
variability, and anatomical--functional displacement
remain plausible contributors.

Clinically, the framework should be viewed as complementary to CTA. CTA remains necessary for assessing perforator course, caliber, branching pattern, intramuscular trajectory, and surgical feasibility. DIRT adds standardized functional information on superficial rewarming behavior. The proposed framework makes this functional information auditable by expressing it as correspondence metrics with {explicit consideration of selected uncertainty contributions}.

Several limitations remain. The cohort was limited and single-center, and external validation is required. CTA annotation was treated as the anatomical reference, but repeated annotation was not available, leaving reference-standard variability unquantified. No independent manual pixel-wise hotspot labels were available, limiting the interpretation of the U-Net baselines. 
The primary correspondence mapping remained two-dimensional. Because CTA and DIRT were not acquired simultaneously, the CTA-derived surface analysis quantifies sensitivity to curvature in the reconstructed CT geometry rather than providing exact three-dimensional registration during DIRT. Repeated measurements were unavailable for umbilical-origin placement, CTA annotation, hotspot-centroid extraction, respiratory motion, and deformable inter-acquisition differences; these residual contributors could not be assigned
defensible numerical standard uncertainties. Temporal radiometric drift and intra-acquisition environmental
variation were not independently quantified; their potential
effects on hotspot segmentation and centroid localization
therefore remain residual limitations. Finally, clinical expert adjudication was performed to assess the plausibility of the automated DIRT--CTA correspondences, but this does not constitute an independent physiological ground truth. Moreover, the assessment was performed by a single clinical expert, precluding evaluation of inter-observer agreement. Prospective intraoperative confirmation remains necessary to establish perforator-level diagnostic accuracy and clinical utility.

Future work should focus on external validation, repeated CTA annotation, independent hotspot labels, patient-specific surface registration, and prospective comparison with intraoperatively identified and selected perforators and flap outcomes.

\section{Conclusion}

This study introduced a multimodal DIRT--CTA measurement framework for anatomical--functional perforator correspondence assessment in DIEP flap planning. By mapping thermographic rewarming centroids and CTA-derived perforator references into a shared umbilicus-centered metric coordinate system, the framework converts DIRT hotspot visualization into quantitative correspondence metrics.

In 20 patients with 83 CTA-derived perforators, ADT achieved a mean patient-level sensitivity of 65.2\% at a predefined 30~mm anatomical correspondence tolerance, with a median patient-specific linking distance of 18.6~mm. Specification-based ToF propagation yielded submillimetric
scaling contributions, while supplementary surface modeling identified only limited effects of surface geometry on hotspot--CTA assignment. These analyses characterize selected geometric
contributors rather than a complete cross-modal uncertainty
budget. Clinical expert adjudication showed exact case-wise
agreement in 75/83 CTA-perforator evaluations (90.4\%),
based on concordant absence of a correspondence or an
expert-indicated location within the ADT component linked
to the same CTA reference. This supports clinical
plausibility, but does not establish perforator-level diagnostic accuracy. Detector comparison showed a sensitivity--selectivity trade-off, with ADT favoring CTA-level coverage and pseudo-label-based U-Net baselines producing more selective outputs.

{The framework supports DIRT as a complementary functional measurement modality that provides reproducible correspondence outputs for multimodal DIEP flap planning.}

\bibliographystyle{IEEEtran}
\bibliography{references}

\end{document}